\pdfoutput=1
\documentclass[11pt,a4paper]{article}

\usepackage[T1]{fontenc}
\usepackage[utf8]{inputenc}
\usepackage{lmodern}
\usepackage{microtype}
\usepackage{amsmath,amssymb,amsthm,bm,mathtools}
\usepackage{graphicx}
\usepackage{booktabs}
\usepackage{enumitem}
\usepackage{xcolor}
\usepackage{placeins}
\usepackage[numbers,sort&compress]{natbib}
\usepackage[hidelinks]{hyperref}
\usepackage[nameinlink,noabbrev]{cleveref}
\usepackage[margin=1in]{geometry}
\numberwithin{equation}{section}
\setlist{nosep}

\title{Inverting Heat with a Physics-Driven Residual RNN:\\
Bayesian Estimation via RML}
\author{J. Nagoor Kani\thanks{Corresponding author. Email: \texttt{kbenasier@gmail.com}.}\\[2pt] {\normalsize Independent Researcher}}
\date{}

\begin{document}
\maketitle

\begin{abstract}
Inverse heat conduction problems (IHCPs) aim to estimate unknown boundary conditions or material properties from noisy temperature measurements. Bayesian inference quantifies the uncertainty of these estimates, but it needs many forward-model evaluations and can therefore be expensive. Randomized maximum likelihood (RML) approximates posterior sampling by solving a set of randomized optimization problems, but each problem still requires repeated forward solutions. In this paper, we combine three components to reduce this burden. A truncated Karhunen--Lo\`eve (K--L) expansion represents the unknown function with a small number of coefficients. A deep residual recurrent neural network (DR-RNN) acts as a physics-driven surrogate of the heat-conduction model. We initialize the first layer of the DR-RNN with the Newton matrix of the implicit Euler step, and we add two optional trainable elements to its residual, a node-wise correction of the time step and a weight on the previous value of the time-dependent input, which are intended to reduce the time-discretization error of large time steps. RML then provides an ensemble of posterior estimates. We test the framework on three one-dimensional problems: (i) estimation of a time-dependent boundary heat flux, (ii) estimation of a time-dependent convective heat-transfer coefficient in a medium with temperature-dependent diffusivity, and (iii) reconstruction of a spatially varying diffusivity field. In all cases, the posterior-mean estimates reproduce the main features of the reference profiles, and the predicted temperatures agree with the measurements. Step-shaped profiles and weakly constrained regions are the most difficult to recover. These results show that the approach can reconstruct unknown boundary quantities and material fields with quantified uncertainty, while the surrogate evaluates batches of forward simulations much faster than the full-order solver. A complete study of the computational savings and of the surrogate error remains for future work.
\end{abstract}


\section{Introduction}
\label{sec:introduction}

Inverse problems ask us to infer unknown properties of a physical system from indirect and noisy observations. In a forward problem, a model maps known parameters, initial conditions, and boundary conditions to measurable quantities. An inverse problem works in the opposite direction: it recovers some of these inputs from measured outputs. Such problems appear throughout science and engineering, but they are often ill-posed. A solution may not exist, may not be unique, or may change strongly with small changes in the data. Sparse measurements, measurement noise, and the smoothing action of the forward operator make the recovery even harder. The difficulty increases when the unknown is a function of space or time instead of a few scalar parameters.

Numerical methods for inverse problems are usually divided into deterministic and stochastic approaches. Deterministic approaches, such as least-squares estimation and regularized optimization \cite{tikhonov1977,engl1996}, search for the parameters that minimize the difference between model predictions and observations. They give useful point estimates, but they do not describe the uncertainty of solutions that are non-unique or sensitive to noise. Bayesian inference removes this limitation. It describes prior knowledge of the unknowns with probability distributions and updates this knowledge with the likelihood of the observed data. The resulting posterior distribution gives both an estimate and a measure of its uncertainty \cite{kaipio2005,tarantola2005,stuart2010}. Bayesian formulations have been applied successfully to inverse heat conduction \cite{wang2004,wang2005}, a field in which deterministic methods have a long history \cite{beck1985,alifanov1994,woodbury2023}.

Exploring the posterior distribution requires many evaluations of the forward model. Markov chain Monte Carlo (MCMC) methods are general tools for posterior sampling, including non-Gaussian posteriors \cite{metropolis1953,hastings1970}, but their cost is high when every proposed state needs a costly numerical simulation. The cost becomes larger in field-inversion problems, where the number of unknowns is large and the forward model is a transient partial differential equation (PDE). Several studies have reduced this cost by sampling methods designed for functions \cite{cotter2013} and by reduced-dimensional representations and surrogate models, such as polynomial-chaos expansions \cite{marzouk2007,marzouk2009,khatoon2019}. In particular, Khatoon et al.~\cite{khatoon2023} combined a polynomial-chaos surrogate with a Karhunen--Lo\`eve (K--L) parameterization to estimate boundary heat flux, and they reported a speed-up of more than 2000 times over a standard solution.

Randomized maximum likelihood (RML) is an optimization-based alternative that generates approximate posterior samples. In RML, the prior realizations and the observed data are perturbed according to their probability models, and each perturbed pair defines one optimization problem. The solutions of many such problems form an ensemble that approximates the posterior distribution. The method has its origin in the geostatistical and reservoir-characterization literature \cite{kitanidis1985,kitanidis1995,oliver1996,reynolds1999,oliver2008}, and a closely related method was later analysed for nonlinear inverse problems under the name randomize-then-optimize \cite{bardsley2014}. Ensemble versions of RML, based on Gauss--Newton or Levenberg--Marquardt iterations, are widely used as iterative ensemble smoothers \cite{gu2007,chen2012,chen2013}. Further studies examined the accuracy of RML samples and proposed corrections for nonlinear or multimodal posteriors \cite{oliver2017,ba2022}. Unlike an MCMC chain, RML needs one optimization per sample, so its efficiency depends on the cost of the forward model and of the gradients used in the minimization.

Surrogate and reduced-order models can lower this cost. A surrogate approximates the input--output map of a high-fidelity model at a smaller cost. Classical choices include polynomial response surfaces, polynomial-chaos expansions, Gaussian-process regression, and reduced-order models based on proper orthogonal decomposition \cite{ghanem1991,kennedy2001,ghattas2021}. Methods based on deep learning have also become popular. Physics-informed neural networks (PINNs) build the governing equations into the training loss \cite{raissi2019,karniadakis2021}, and they have been applied to heat-transfer problems with unknown boundary conditions \cite{cai2021}. Bayesian versions of PINNs and ensembles of PINNs provide uncertainty estimates for inverse problems \cite{yang2021,jiang2023}, and deep convolutional networks have been used as surrogates for uncertainty quantification \cite{zhu2018}. Whatever the type of surrogate, its value depends on how well it reproduces the governing model in the region of parameter space that the inversion explores.

In this work, we use a physics-driven deep residual recurrent neural network (DR-RNN) as the forward surrogate inside RML. The DR-RNN was introduced for model reduction by Nagoor Kani and Elsheikh \cite{nagoor2017,nagoor2019}. Its recurrent layers correspond to successive residual-reduction steps of the discretized governing equations, and not only to learned feature transformations. This structure allows the network to approximate the forward dynamics while keeping the residual form of the original model. We initialize the first layer of the network with the Newton matrix of the implicit Euler step, so that training starts from an approximate implicit solver. We also add two optional trainable elements to the residual, a node-wise correction of the time step and a weight on the previous value of the time-dependent input, which can reduce the time-discretization error when the surrogate uses large time steps. To represent an uncertain function with few unknowns, we combine the surrogate with a truncated K--L expansion \cite{loeve1978,ghanem1991}. The expansion writes a correlated random field as a finite sum of modes with random coefficients, so the inversion estimates a small coefficient vector instead of the whole field.

The contribution of this study is the integration of the K--L parameterization and a modified DR-RNN surrogate within RML-based Bayesian inference. The K--L expansion reduces the number of unknowns, the DR-RNN approximates the forward response, and RML uses this approximation in the optimization problems that produce an ensemble of posterior estimates. We study the method on inverse heat conduction problems, in which temperature measurements are used to estimate quantities that affect heat transfer but cannot be measured directly. These quantities can be a time-dependent boundary heat flux, a convective coefficient, a heat source, or a thermophysical property such as thermal diffusivity. Estimating them is important in thermal process monitoring, quenching, electronic cooling, and aerospace and nuclear systems, where the thermal load is hard to measure \cite{wang2004,beck1985,alifanov1994,woodbury2023,khatoon2023,jiang2023}. When the form of the unknown is not known in advance, it is natural to treat the estimation as the reconstruction of a function, and not as the identification of a few parameters.

We test the framework on three one-dimensional problems. The first is the reconstruction of a time-dependent boundary heat flux from internal temperature measurements. The second is the estimation of a time-dependent convective heat-transfer coefficient in a model with temperature-dependent diffusivity. The third is the reconstruction of a spatially varying diffusivity field. Together, these problems cover both time-dependent boundary quantities and spatially distributed material properties.

The paper is organized as follows. Section~\ref{sec:problem_setup} gives the Bayesian formulation and the governing heat-transfer equations. Section~\ref{sec:methodology} describes the K--L parameterization, the RML procedure, and the DR-RNN surrogate. Section~\ref{sec:results} presents the numerical results for the three test problems. Section~\ref{sec:conclusions} gives the conclusions and the main directions for future work.

\section{Problem Set-Up}
\label{sec:problem_setup}

\subsection{Bayesian Formulation}

We formulate the inverse heat conduction problems in a Bayesian framework \cite{kaipio2005,tarantola2005,stuart2010}. Instead of seeking a single estimate, the Bayesian formulation describes the uncertainty of the unknowns with a probability density that is conditioned on the temperature measurements. This density is called the posterior. It combines the prior, which describes what is known before the measurements, with the likelihood, which describes the information in the data. An ensemble of posterior realizations gives both representative estimates and their uncertainty.

Let the unknown quantities be collected in an $N_m$-dimensional vector $\bm{m}$. The forward model, evaluated at the measurement locations and times, is denoted by $g_h$. For a given $\bm{m}$, the predicted data are
\begin{equation}
    \bm{d}_h = g_h(\bm{m}),
    \label{eq:predicted_data}
\end{equation}
where $\bm{d}_h$ is an $N_{d_h}$-dimensional vector of predicted temperatures. The observed data are
\begin{equation}
    \bm{d}_{h,\mathrm{obs}} = g_h(\bm{m}_{\mathrm{true}})+\bm{\xi}_{\mathrm{true}},
    \label{eq:observed_data}
\end{equation}
where $\bm{m}_{\mathrm{true}}$ is the unknown true model vector and $\bm{\xi}_{\mathrm{true}}$ is the measurement error. The error is Gaussian with zero mean and covariance matrix $\bm{C}_D$,
\begin{equation}
    \bm{\xi}\sim\mathcal{N}(\bm{0},\bm{C}_D).
    \label{eq:measurement_error}
\end{equation}
For independent errors, $\bm{C}_D$ is diagonal; with a common standard deviation $\sigma_d$, $\bm{C}_D=\sigma_d^2\bm{I}$.

Let $f(\bm{m})$ be the prior density of the unknown vector. By Bayes' theorem, the posterior density $\pi(\bm{m})$ is
\begin{equation}
\begin{aligned}
    \pi(\bm{m})
    &\equiv f(\bm{m}\mid\bm{d}_{h,\mathrm{obs}})\\
    &=\frac{f(\bm{d}_{h,\mathrm{obs}}\mid\bm{m})f(\bm{m})}
    {f(\bm{d}_{h,\mathrm{obs}})}\\
    &=a_d\,L(\bm{m}\mid\bm{d}_{h,\mathrm{obs}})f(\bm{m}),
\end{aligned}
    \label{eq:bayes_posterior}
\end{equation}
where $L(\bm{m}\mid\bm{d}_{h,\mathrm{obs}})$ is the likelihood and $a_d$ is a normalizing constant. The prior can express admissible ranges, smoothness, and correlations of the unknowns. In this work, Gaussian-process priors describe the uncertain fields. We explore the posterior with the RML procedure of Section~\ref{subsec:rml}.

\subsection{Governing Heat-Transfer Equations}

The physical process is governed by the transient heat-transfer equation \cite{carslaw1959}. Depending on the test problem, the unknown vector $\bm{m}$ describes a boundary heat flux, a convective heat-transfer coefficient, or a thermophysical property of the medium. On a spatial domain $\Omega\subseteq\mathbb{R}^{n}$, the general form of the equation is
\begin{equation}
    \frac{\partial u(\bm{x},t)}{\partial t}
    =\nabla\cdot\left(k(\bm{x},u)\nabla u(\bm{x},t)\right)
    +s(\bm{x}),
    \qquad \bm{x}\in\Omega,
    \label{eq:heat_governing}
\end{equation}
with the initial and boundary conditions
\begin{equation}
\begin{cases}
    u(\bm{x},0)=u_0(\bm{x}), & \bm{x}\in\Omega,\\[3pt]
    u(\bm{x},t)=u_D, & \bm{x}\in\partial\Omega_D,\\[3pt]
    -k(\bm{x},u)\nabla u(\bm{x},t)\cdot\bm{n}=q,
    & \bm{x}\in\partial\Omega_N.
\end{cases}
    \label{eq:heat_conditions}
\end{equation}
Here, $u(\bm{x},t)$ is the temperature and $u_0(\bm{x})$ is its initial distribution. The coefficient $k(\bm{x},u)$ is the effective thermal diffusivity, for constant density and specific heat capacity, and $s(\bm{x})$ is a heat source. The temperature $u_D$ is prescribed on the Dirichlet boundary $\partial\Omega_D$, $q$ is the heat flux on the Neumann boundary $\partial\Omega_N$, and $\bm{n}$ is the outward unit normal.

The data vector $\bm{d}_{h,\mathrm{obs}}$ contains temperature measurements at a finite number of locations and times. For compactness, the governing equation and the boundary conditions can be written as residual operators,
\begin{align}
    \mathcal{R}_{\Omega}[u;\bm{m}](\bm{x},t)
    &=0,
    &&\bm{x}\in\Omega,\quad t\in(0,T],
    \label{eq:operator_interior}\\
    \mathcal{C}_{\partial\Omega}[u;\bm{m}](\bm{x},t)
    &=0,
    &&\bm{x}\in\partial\Omega,\quad t\in(0,T],
    \label{eq:operator_boundary}
\end{align}
where $\mathcal{R}_{\Omega}$ is the residual of the governing equation and $\mathcal{C}_{\partial\Omega}$ enforces the boundary conditions. Together with the initial condition, \cref{eq:operator_interior,eq:operator_boundary} define the forward problem for a given $\bm{m}$.

The inverse problem is to infer $\bm{m}$ from the temperature measurements, so that the predicted temperature field satisfies the governing equation and its initial and boundary conditions. This is done by minimizing an objective function that measures the difference between predicted and observed temperatures and, when needed, includes the prior information. The next section describes the parameterization and the surrogate-assisted optimization used for this purpose.

\section{Methodology}
\label{sec:methodology}

The proposed framework has three parts. First, a K--L expansion reduces the unknown function to a small vector of coefficients (Section~\ref{subsec:kl_expansion}). Second, RML turns the Bayesian inference for these coefficients into a set of optimization problems (Section~\ref{subsec:rml}). Third, a DR-RNN with a Newton-initialized first layer replaces the expensive forward model inside these optimization problems (Section~\ref{sec:dr_rnn}). Section~\ref{subsec:workflow} summarizes the complete procedure.

\subsection{Karhunen--Lo\`eve Expansion for Prior Modelling}
\label{subsec:kl_expansion}

In a Bayesian IHCP, an unknown function of space or time is often represented by its values at many discrete points. A fine discretization therefore creates a large number of unknowns and makes posterior estimation expensive. To obtain a compact representation, we describe the uncertain function by a finite number of K--L modes, following the classical random-field formulations \cite{loeve1978,ghanem1991}. The expansion uses the covariance structure of the prior and turns the estimation of the whole function into the estimation of a few modal coefficients. This parameterization has been used for Bayesian inversion of boundary heat flux and of other fields \cite{marzouk2009,khatoon2023}.

Let $\zeta$ denote the coordinate of the unknown function, which is time for the first two test problems and space for the third. The K--L representation of the unknown function is
\begin{equation}
    \bm{m}(\zeta)
    =
    \left\langle\bm{m}(\zeta)\right\rangle
    +
    \sum_{k=1}^{\infty}
    \sqrt{\lambda_k}\,\phi_k(\zeta)c_k,
\end{equation}
where $\left\langle\bm{m}(\zeta)\right\rangle$ is the prior mean, and $\lambda_k$ and $\phi_k(\zeta)$ are the eigenvalues and eigenfunctions of the covariance kernel. The coefficients $c_k$ are independent standard normal random variables,
\begin{equation}
    c_k\sim\mathcal{N}(0,1).
\end{equation}
The eigenvalues and eigenfunctions solve the Fredholm integral eigenvalue problem
\begin{equation}
    \int_D C(\zeta_1,\zeta_2)\phi_k(\zeta_2)\,d\zeta_2
    =
    \lambda_k\phi_k(\zeta_1),
\end{equation}
where $C(\zeta_1,\zeta_2)$ is the covariance kernel. We use the squared-exponential (Gaussian) kernel
\begin{equation}
    C_{\theta}(\zeta_1,\zeta_2)
    =
    \theta\exp\left(
    -\frac{|\zeta_1-\zeta_2|^{2}}{2\tau^2}
    \right).
    \label{eq:kl_covariance}
\end{equation}
The correlation length $\tau$ (a correlation time for time-dependent fields) is assumed known, and the scale parameter $\theta$ is a hyperparameter. By Mercer's theorem, the kernel can be written as
\begin{equation}
    C(\zeta_1,\zeta_2)
    =
    \sum_{k=1}^{\infty}
    \lambda_k\phi_k(\zeta_1)\phi_k(\zeta_2).
\end{equation}

In practice, we keep only the first $n$ modes,
\begin{equation}
    \bm{m}_n(\zeta)
    =
    \left\langle\bm{m}(\zeta)\right\rangle
    +
    \sum_{k=1}^{n}
    \sqrt{\lambda_k}\,\phi_k(\zeta)c_k,
    \label{eq:kl_truncated}
\end{equation}
whose covariance is
\begin{equation}
    C_n(\zeta_1,\zeta_2)
    =
    \sum_{k=1}^{n}
    \lambda_k\phi_k(\zeta_1)\phi_k(\zeta_2).
\end{equation}
This covariance approaches the full covariance as $n$ increases. The inverse problem is then formulated for the coefficient vector $\bm{c}=[c_1,\ldots,c_n]^{T}$, and not for the function values at every grid point. The expansion reduces the dimension of the unknown space and introduces prior information through the covariance, which acts as a regularization of the ill-posed problem.

\subsection{Posterior Distribution and Randomized Maximum Likelihood}
\label{subsec:rml}

With the K--L representation, the prior of the unknown function is described by the coefficients $\bm{c}$. Because these coefficients are independent standard normal variables, their prior density is
\begin{equation}
    f(\bm{c})
    \propto
    \exp\left(-\frac{1}{2}\bm{c}^{T}\bm{c}\right).
\end{equation}
The posterior density, conditioned on the observed data $\bm{d}_{h,\mathrm{obs}}$, is then
\begin{equation}
    \pi\bigl(\bm{m}(\bm{c})\bigr)
    =
    a_d^*
    \exp\left[
    -\mathcal{O}\bigl(\bm{m}(\bm{c})\bigr)
    \right],
\end{equation}
where $a_d^*$ is a normalizing constant. For independent measurement errors with a common standard deviation $\sigma_d$, the objective function is
\begin{equation}
\mathcal{O}\bigl(\bm{m}(\bm{c})\bigr)
    =
    \frac{1}{2}\bm{c}^{T}\bm{c}
    +
    \frac{1}{2\sigma_d^2}
    \left[
    g_h\bigl(\bm{m}(\bm{c})\bigr)-\bm{d}_{h,\mathrm{obs}}
    \right]^{T}
    \left[
    g_h\bigl(\bm{m}(\bm{c})\bigr)-\bm{d}_{h,\mathrm{obs}}
    \right].
\end{equation}
Here, $g_h(\bm{m}(\bm{c}))$ are the temperatures predicted by the forward model. The first term comes from the prior and acts as a regularization term. The second term measures the mismatch between predicted and observed temperatures and encourages agreement with the data.

To obtain approximate posterior realizations, we use RML \cite{kitanidis1995,oliver1996,oliver2008}. The method starts by drawing $N_e$ independent realizations from the prior. In the K--L parameterization, these are coefficient vectors $\bm{c}_{\mathrm{uc},\ell}$, for $\ell=1,\ldots,N_e$. For each realization, a perturbed data vector is created,
\begin{equation}
    \bm{d}_{h,\mathrm{uc},\ell}
    =
    \bm{d}_{h,\mathrm{obs}}+\bm{\xi}_{\ell},
    \qquad \ell=1,\ldots,N_e,
\end{equation}
where $\bm{\xi}_{\ell}$ is a random draw from the measurement-error distribution. Each prior realization is then updated by minimizing an objective function that penalizes the distance from that realization and the mismatch with its perturbed data,
\begin{equation}
\begin{aligned}
    \bm{c}_{\ell}^{*}
    =\underset{\bm{c}}{\operatorname{arg\,min}}\;
    \Bigg\{&
    \frac{1}{2}
    \left(\bm{c}-\bm{c}_{\mathrm{uc},\ell}\right)^{T}
    \left(\bm{c}-\bm{c}_{\mathrm{uc},\ell}\right)\\
    &+
    \frac{1}{2\sigma_d^2}
    \left[
    g_h\bigl(\bm{m}(\bm{c})\bigr)
    -\bm{d}_{h,\mathrm{uc},\ell}
    \right]^{T}
    \left[
    g_h\bigl(\bm{m}(\bm{c})\bigr)
    -\bm{d}_{h,\mathrm{uc},\ell}
    \right]
    \Bigg\},
\end{aligned}
\end{equation}
for $\ell=1,\ldots,N_e$. The optimized vectors $\bm{c}_{\ell}^{*}$ are used in the truncated K--L expansion to construct the posterior realizations of the unknown function. For linear forward models with Gaussian priors and errors, these realizations are exact posterior samples; for nonlinear models they are approximate \cite{bardsley2014,oliver2017}.

As a result, the field-estimation problem becomes $N_e$ optimization problems that involve only the $n$ retained K--L coefficients. The dimension of each problem depends on the number of modes $n$, and not on the number of grid points of the forward model. This separation between the field representation and the forward discretization gives a reduced-dimensional formulation for uncertainty estimation in IHCPs.

\subsection{DR-RNN Architecture and Reduced-Order Surrogate}
\label{sec:dr_rnn}

Each RML optimization problem needs many forward solutions. To reduce this cost, we use the physics-driven DR-RNN of Nagoor Kani and Elsheikh \cite{nagoor2017,nagoor2019} as a surrogate for the forward model. We keep the layer structure of the original network and initialize its first layer with the Newton matrix of the implicit Euler step. In addition, we add two optional trainable elements to the residual: a node-wise correction of the time step and a weight on the previous value of the time-dependent input. These two elements extend the basic structure of the DR-RNN of \cite{nagoor2017,nagoor2019}, whereas the Newton matrix changes only the initialization. This section summarizes the original architecture and then describes the extensions.

Consider a nonlinear dynamical system
\begin{equation}
    \frac{d\bm{y}}{dt}
    = \bm{A}\bm{y}+\bm{F}\bigl(\bm{y},\bm{g}(t)\bigr),
    \label{eq:dr_system}
\end{equation}
where $\bm{y}\in\mathbb{R}^{n_y}$ is the state vector, $\bm{A}\in\mathbb{R}^{n_y\times n_y}$ is the matrix of the linear part, and $\bm{F}\in\mathbb{R}^{n_y}$ is the nonlinear part, evaluated component-wise. The time-dependent input $\bm{g}(t)$ is, for example, a boundary heat flux or a heat-transfer coefficient. The model parameters $\bm{m}$, such as a diffusivity field, enter through $\bm{A}$ and $\bm{F}$.

The DR-RNN is built from the residual equation of a numerical time-integration scheme. Implicit schemes are often used for nonlinear systems because they allow larger time steps while remaining stable \cite{ascher1998}. The implicit Euler method applied to \cref{eq:dr_system} gives the residual
\begin{equation}
    \bm{r}_{t+1}
    =
    \bm{y}_{t+1}-\bm{y}_{t}
    -\Delta t\,\Bigl[\bm{A}\bm{y}_{t+1}
    +\bm{F}\bigl(\bm{y}_{t+1},\bm{g}_{t+1}\bigr)\Bigr].
    \label{eq:dr_residual}
\end{equation}
A conventional solver finds, at each time step, a state $\bm{y}_{t+1}$ that makes this residual sufficiently small, usually with an iterative method such as Newton's method. When many simulations are needed, each with many time steps and nonlinear iterations, this procedure becomes expensive.

\textbf{Modified residual (optional).} Implicit Euler is only first-order accurate in time. When the DR-RNN uses a much larger time step than the solver that generates the data, the time-discretization error can become significant. For such cases, \cref{eq:dr_residual} can be replaced by
\begin{equation}
    \bm{r}_{t+1}
    =
    \bm{y}_{t+1}-\bm{y}_{t}
    -\Delta t\,\bm{\chi}\circ\Bigl[\bm{A}\bm{y}_{t+1}
    +\bm{F}\bigl(\bm{y}_{t+1},\widetilde{\bm{g}}_{t+1}\bigr)\Bigr],
    \qquad
    \widetilde{\bm{g}}_{t+1}=(1-\omega)\,\bm{g}_{t+1}+\omega\,\bm{g}_{t}.
    \label{eq:dr_residual_mod}
\end{equation}
Here, $\bm{\chi}\in\mathbb{R}^{n_y}$ is a trainable node-wise correction of the time step, with initial value $\bm{1}$, and $\omega$ is a trainable weight on the previous value of the input, with initial value $0$. For $\bm{\chi}=\bm{1}$ and $\omega=0$, \cref{eq:dr_residual_mod} is the implicit Euler residual of \cref{eq:dr_residual}. The correction $\bm{\chi}$ lets each node use an effective time step $\chi_i\Delta t$ that differs slightly from $\Delta t$, so that the network can compensate part of the time-discretization error of the coarse step. The weight $\omega$ takes into account that the input changes during the step, whereas implicit Euler uses only its value at the end of the step: $\omega=0$ gives the implicit Euler treatment of the input, and $\omega=1/2$ gives the trapezoidal (Crank--Nicolson) treatment. Together, these two elements add only $n_y+1$ parameters, and they keep the residual structure of the network.

Two constraints keep the modified residual consistent with the physics. A negative $\chi_i$ would reverse the sign of the diffusion term at node $i$ and could make the scheme unstable; we therefore write $\chi_i=\exp(\hat{\chi}_i)$ and train $\hat{\chi}_i$, with initial value $0$, so that $\bm{\chi}$ stays positive. The weight $\omega$ is kept in $[0,1]$, so that $\widetilde{\bm{g}}_{t+1}$ is a convex combination of the input values at the two ends of the step. Once training is finished, $\bm{\chi}$ and $\omega$ are fixed; they are therefore tuned to the range of inputs and parameters represented in the training set. In Test Problems 2 and 3 of Section~\ref{sec:results}, the surrogate with the implicit Euler residual already has an error below the measurement noise, and training $\bm{\chi}$ and $\omega$ did not improve the estimates; there, the two elements are kept at $\bm{\chi}=\bm{1}$ and $\omega=0$.

\textbf{Layers.} The DR-RNN replaces the nonlinear iterations by a fixed sequence of $K$ residual-based updates. Let $\bm{y}_{t+1}^{(0)}=\bm{y}_t$. At layer $k$, the residual $\bm{r}_{t+1}^{(k)}$ is computed by inserting $\bm{y}_{t+1}^{(k-1)}$ into \cref{eq:dr_residual_mod}, and the state is updated as
\begin{equation}
\bm{y}_{t+1}^{(k)}
=
\begin{cases}
\bm{y}_{t+1}^{(k-1)}
-\bm{w}\circ
\phi_h\!\left(\bm{U}\bm{r}_{t+1}^{(k)}\right),
& k=1,\\[8pt]
\bm{y}_{t+1}^{(k-1)}
-\displaystyle
\frac{\eta_k}{\sqrt{G_k+\epsilon}}\,
\bm{r}_{t+1}^{(k)},
& k>1.
\end{cases}
\label{eq:dr_layers}
\end{equation}
Here, $\bm{U}$, $\bm{w}$, and $\eta_k$ are trainable quantities, $\circ$ denotes element-wise multiplication, and $\phi_h$ is an activation function ($\tanh$ in this work). The residual scaling factor $G_k$ is updated as
\begin{equation}
    G_k
    =
    \gamma\left\|\bm{r}_{t+1}^{(k)}\right\|^2
    +\kappa\, G_{k-1},
    \qquad G_0=0,
    \label{eq:gk}
\end{equation}
where $\gamma$ and $\kappa$ are weighting factors, and $\epsilon>0$ prevents division by zero. This scaling is inspired by RMSprop \cite{tieleman2012}. RMSprop scales parameter updates with a weighted average of squared gradients, whereas the DR-RNN scales the state updates with the squared norm of the residual. The residual gives the direction of the update, and $G_k$ controls its step size. The output of the network is the state after the last layer, $\bm{y}_{t+1}^{(\mathrm{RNN})}=\bm{y}_{t+1}^{(K)}$; this corresponds to the output layer of \cite{nagoor2017} with its weight matrix fixed to the identity, as in all examples of that work.

\textbf{Newton initialization.} For small arguments, $\phi_h$ is close to the identity, so the first layer is a correction of the form $\bm{y}_{t+1}^{(1)}\approx\bm{y}_t-\bm{w}\circ(\bm{U}\bm{r}_{t+1}^{(1)})$. The exact Newton correction for the modified residual of \cref{eq:dr_residual_mod} is $\bigl(\bm{I}-\Delta t\,\operatorname{diag}(\bm{\chi})\,\bm{J}\bigr)^{-1}\bm{r}$, where $\bm{J}=\partial(\bm{A}\bm{y}+\bm{F})/\partial\bm{y}$ is the Jacobian of the right-hand side. Because $\bm{\chi}=\bm{1}$ at the start of training, this is the Newton correction of the implicit Euler residual, and we initialize $\bm{U}=(\bm{I}-\Delta t\,\bm{J}_0)^{-1}$, with $\bm{J}_0$ evaluated at the initial state, and $\bm{w}=\bm{1}$. The network then starts as an approximate implicit Euler solver, and training only has to refine it. In preliminary tests, a start from the identity matrix did not give an accurate surrogate within the same number of training epochs.

The main feature of the DR-RNN is that its layers follow the steps of a numerical solution of the governing equations, and not only a learned input--output map. For this reason, the network is well suited to problems in which many forward realizations are needed, and it can use larger time steps than the stability limit of explicit schemes while keeping the time-discretization error small. Nagoor Kani and Elsheikh \cite{nagoor2017} report that the cost of a time step is reduced from $O(n_y^3)$ to $O(n_y^2)$ for nonlinear dense systems and from $O(n_y^2)$ to $O(n_y)$ for sparse systems. With the Newton initialization, however, $\bm{U}$ is a dense matrix even when $\bm{J}$ is sparse, so the first layer costs $O(n_y^2)$ per time step, while the layers $k>1$ keep the cost of the original network. For the coarse grids used here ($n_y\leq 25$), this additional cost is negligible compared with the cost of the full-order solver.

The DR-RNN provides two kinds of model reduction. Temporal reduction means that the network advances the solution with a larger time step than the numerical solver. Spatial reduction means that the network is built on a uniform grid that is much coarser than the grid of the forward solver used for data generation. Both reductions decrease the cost of each forward evaluation inside the RML optimization problems.

\subsection{Overall Computational Workflow}
\label{subsec:workflow}

The complete procedure for a given inverse problem is:
\begin{enumerate}[label=(\arabic*)]
    \item Choose the prior mean, the correlation length $\tau$, and the number of modes $n$, and compute the K--L eigenvalues and eigenfunctions of the covariance kernel.
    \item Train the DR-RNN of Section~\ref{sec:dr_rnn} on solutions of the forward problem generated from random realizations of the unknown function, using a coarser time step and grid than the forward solver. The first layer starts from the Newton matrix. The time-step correction $\bm{\chi}$ and the input weight $\omega$ are either trained together with the other parameters or kept at $\bm{\chi}=\bm{1}$ and $\omega=0$.
    \item Generate the noisy observations $\bm{d}_{h,\mathrm{obs}}$. For each of the $N_e$ ensemble members, draw a prior coefficient vector $\bm{c}_{\mathrm{uc},\ell}$ and a perturbed data vector $\bm{d}_{h,\mathrm{uc},\ell}$.
    \item Solve the $N_e$ optimization problems of Section~\ref{subsec:rml} with the DR-RNN as forward model.
    \item Reconstruct the function from each optimized coefficient vector $\bm{c}^{*}_\ell$. The ensemble mean is the posterior-mean estimate, and the ensemble spread gives the uncertainty bands.
\end{enumerate}

\section{Numerical Results and Discussion}
\label{sec:results}

This section tests the framework on three inverse heat conduction problems. In the first, a time-dependent boundary heat flux is estimated from temperature measurements inside a slab. In the second, the time-dependent convective heat-transfer coefficient $h(t)$ is estimated for a plate with one insulated surface and one surface that exchanges heat with the environment by convection; the diffusivity of the material depends on temperature. In the third, a spatially varying diffusivity field is estimated in a transient heat-diffusion problem. In every problem, the unknown depends on either time or space, and it is represented by the K--L expansion of Section~\ref{subsec:kl_expansion}.

\subsection{Evaluation Metrics}
\label{subsec:metrics}

We measure the accuracy of the reconstructed unknown with the coefficient of determination $R^2$ and the maximum relative error $\varepsilon_{\max}$. For an ensemble of $N_e$ reconstructed fields, the mean coefficient of determination and the maximum relative error are
\begin{equation}
\begin{aligned}
\overline{R^2}
&=
\frac{1}{N_e}\sum_{i=1}^{N_e}R_i^2,
\qquad
R_i^2
=
1-
\frac{
\left\|\bm{m}_{\mathrm{ref}}^{(i)}
-\widehat{\bm{m}}^{(i)}\right\|_2^2
}{
\left\|\bm{m}_{\mathrm{ref}}^{(i)}
-\overline{\bm{m}}_{\mathrm{ref}}^{(i)}\right\|_2^2
},\\[4pt]
\varepsilon_{\max}
&=
\max_{i=1,\ldots,N_e}
\frac{
\left\|\bm{m}_{\mathrm{ref}}^{(i)}-\widehat{\bm{m}}^{(i)}\right\|_2
}{
\left\|\bm{m}_{\mathrm{ref}}^{(i)}\right\|_2
}.
\end{aligned}
\label{eq:metrics}
\end{equation}
Here, $\bm{m}_{\mathrm{ref}}^{(i)}$ and $\widehat{\bm{m}}^{(i)}$ denote the reference and reconstructed vectors for member $i$, and $\overline{\bm{m}}_{\mathrm{ref}}^{(i)}$ is the mean of the reference vector. Tables~\ref{tab:heat-flux}, \ref{tab:h-inversion}, and~\ref{tab:material-inversion} report these two metrics only.

\subsection{Test Problem 1: Boundary Heat-Flux Estimation}
\label{subsec:tp1}

We first estimate an unknown boundary heat flux in a one-dimensional slab, a classical inverse heat conduction problem \cite{beck1985,alifanov1994,woodbury2023,wang2004}. A time-dependent heat flux $q(t)$ is applied at $x=0$, and the boundary $x=L$ is insulated. The slab has the uniform initial temperature $u_0$. The forward problem is
\begin{equation}
\frac{\partial u}{\partial t}
=
\alpha\frac{\partial^2 u}{\partial x^2},
\qquad 0<x<L,\quad t>0,
\end{equation}
with the initial condition
\begin{equation}
u(x,0)=u_0,
\qquad 0\leq x\leq L,
\end{equation}
and the boundary conditions
\begin{equation}
\left.\frac{\partial u}{\partial x}\right|_{x=L}=0,
\qquad
-k\left.\frac{\partial u}{\partial x}\right|_{x=0}=q(t),
\qquad t>0.
\end{equation}
The thermal diffusivity is $\alpha=k/(\rho c_p)$, where $k$ is the thermal conductivity, $\rho$ is the density, and $c_p$ is the specific heat capacity.

For a known $q(t)$, the temperature field $u(x,t)$ is computed with a second-order finite-difference method in space \cite{leveque2007} and a fourth-order Runge--Kutta method in time. The domain has 201 equally spaced grid points and the time step is $0.01$. These choices were checked against analytical solutions to confirm convergence.

The inverse problem is to estimate $q(t)$ from temperature measurements at $x=L/4$. We consider four reference profiles: triangular, step, sine--cosine, and triangular--sine. The sine--cosine profile is
\begin{equation}
q(t)=\tfrac{1}{5}\left[1+\sin(\pi t)+\cos(\pi t)
+\sin(2\pi t)+\cos(2\pi t)+\sin(3\pi t)\right].
\end{equation}

The heat flux is represented by a K--L expansion with prior mean $\langle q(t)\rangle=0.5$ and the Gaussian kernel of \cref{eq:kl_covariance}. We use the correlation time $\tau=0.1$ and $n=15$ modes in all cases. Synthetic measurements are generated by solving the forward problem with the reference flux and adding Gaussian noise with standard deviation $\sigma_d=0.005$. The sensor is at $x=0.25$ and measurements are taken at intervals of $0.05$.

The DR-RNN is trained once, with data generated from random realizations of three of the four flux profiles. The training data are sampled with the time step $\Delta t=0.05$, which gives 20 time intervals, whereas the numerical solver uses $\Delta t=0.01$, which gives 100 intervals. The network is also built on a uniform spatial grid that is much coarser than the grid of the numerical solver. The trained surrogate is then used to estimate all four profiles, including the profile that was not used for training. RML with $N_e=500$ optimization problems provides the ensemble of optimized K--L coefficients, and the posterior-mean flux is the average of the corresponding reconstructed fluxes.

\begin{figure}[!t]
\centering
\includegraphics[width=0.92\linewidth]{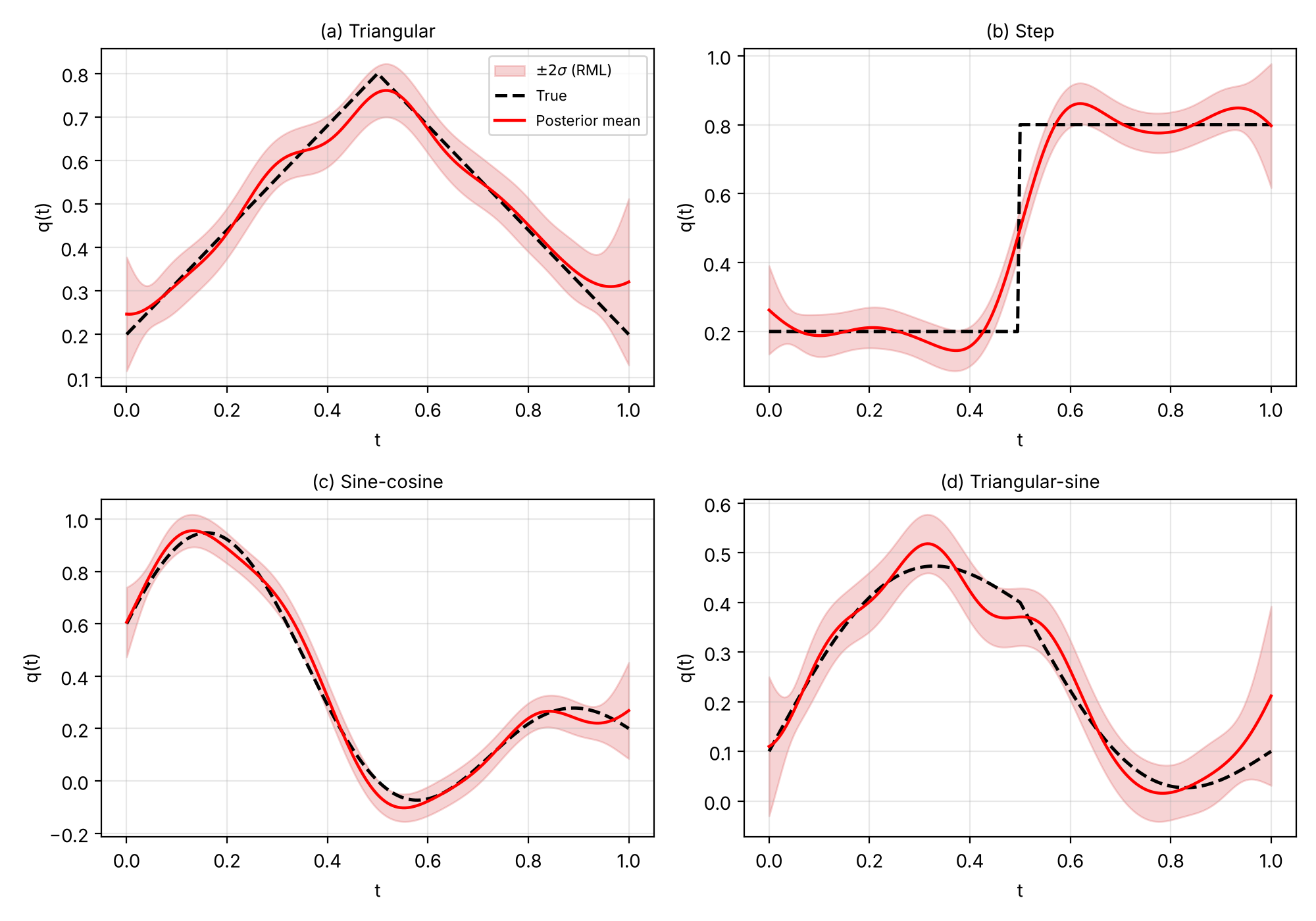}
\caption{Test Problem 1: reconstruction of the time-dependent boundary heat flux $q(t)$ for the (a) triangular, (b) step, (c) sine--cosine, and (d) triangular--sine profiles. Black dashed curves show the reference fluxes, red curves show the RML posterior means, and shaded regions show the $\pm 2\sigma$ uncertainty bands of the ensemble.}
\label{fig:heat-flux-profiles}
\end{figure}

\Cref{fig:heat-flux-profiles} compares the estimated and reference fluxes. All other settings of the inverse problem are the same in the four cases, so the results can be compared directly. The triangular profile in panel (a) is reconstructed with good agreement. The step profile in panel (b) is more difficult because of its discontinuity: the main features are captured, but oscillations remain in the estimate. In panel (c), the sine--cosine profile is recovered with very good agreement. Panel (d) shows the triangular--sine profile, for which the main trend is reproduced. The uncertainty bands become wider near the end of the time interval in all four cases. In general, the posterior-mean fluxes reproduce the main behaviour of the reference profiles.

An important point is that the surrogate is trained only once, with a limited set of data. After training, the same surrogate estimates fluxes that were not in the training set. It can therefore be applied to new profiles without separate training for each profile, which shows some ability to generalize beyond the training data.

\begin{figure}[!t]
\centering
\includegraphics[width=0.92\linewidth]{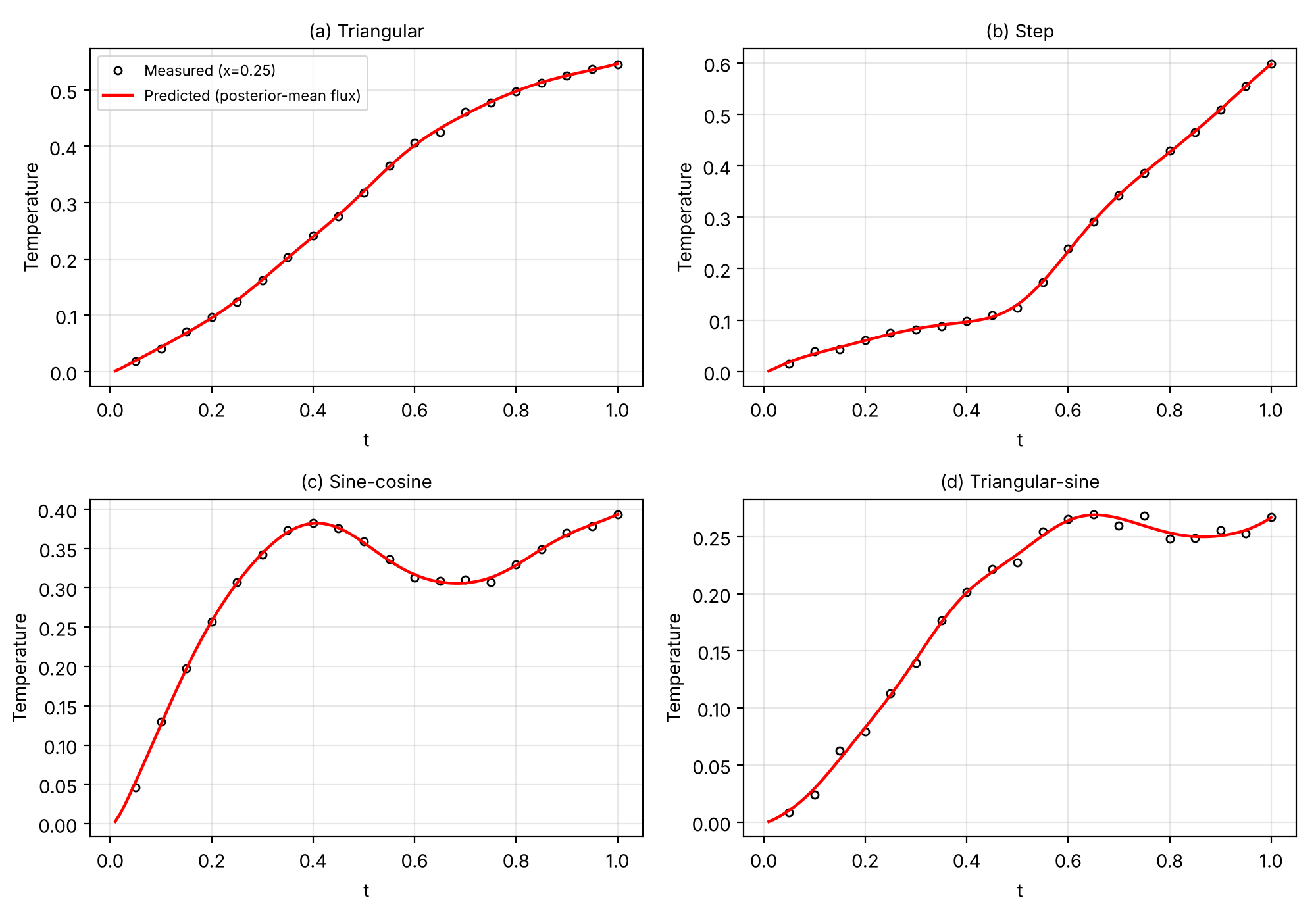}
\caption{Test Problem 1: comparison of measured and predicted temperature histories at the sensor location $x=0.25$ for the (a) triangular, (b) step, (c) sine--cosine, and (d) triangular--sine heat-flux profiles. Black circles show the noisy measurements and red curves show the temperatures predicted with the posterior-mean flux.}
\label{fig:heat-flux-temperatures}
\end{figure}

To check the estimates, we use the posterior-mean flux to predict the temperature at $x=0.25$ and compare it with the noisy measurements. \Cref{fig:heat-flux-temperatures} shows that the predictions follow the measurements for the four profiles. \Cref{tab:heat-flux} summarizes the accuracy. The mean $R^2$ of the flux is between 0.949 and 0.993, and the maximum relative error is between 0.079 and 0.168. The temperature $R^2$ is above 0.998 for all profiles. This difference is expected in an ill-posed problem: a very good temperature fit does not guarantee an equally accurate estimate of the unknown flux, because temperature responds only weakly to some features of the flux.

\begin{table}[!htbp]
\centering
\small
\caption{Test Problem 1: accuracy of the reconstructed boundary heat flux and of the corresponding temperature predictions. For each profile, the table gives the mean coefficient of determination $\overline{R^2}$ and the maximum relative error $\varepsilon_{\max}$ (Section~\ref{subsec:metrics}).}
\label{tab:heat-flux}
\begin{tabular}{lcccc}
\toprule
Metric & Triangular & Step & Sine--cosine & Triangular--sine \\
\midrule
$\overline{R^2}$ (heat flux) & 0.9714 & 0.9487 & 0.9930 & 0.9632 \\
$\varepsilon_{\max}$ (heat flux) & 0.0791 & 0.1420 & 0.0865 & 0.1676 \\
$\overline{R^2}$ (temperature) & 0.9997 & 0.9995 & 0.9987 & 0.9985 \\
$\varepsilon_{\max}$ (temperature) & 0.0123 & 0.0196 & 0.0148 & 0.0234 \\
\bottomrule
\end{tabular}
\end{table}
\FloatBarrier

\subsection{Test Problem 2: Time-Dependent Convective Heat-Transfer Coefficient}
\label{subsec:tp2}

The second problem is transient heat conduction in a one-dimensional domain $0<x<L$ over the time interval $0<t\leq t_f$. The thermal diffusivity depends exponentially on the temperature $u(x,t)$. The left boundary is adiabatic, and the right boundary exchanges heat by convection with an unknown, time-dependent heat-transfer coefficient $h(t)$. Bayesian estimation of unknown boundary conditions and thermal parameters is a well-established approach in inverse heat conduction \cite{wang2004,beck1985,woodbury2023}.

The nonlinear heat conduction model is
\begin{equation}
\frac{\partial u}{\partial t}
=
\frac{\partial}{\partial x}
\left[
\alpha(u)\frac{\partial u}{\partial x}
\right],
\qquad 0<x<L,\quad 0<t\leq t_f,
\label{eq:governing}
\end{equation}
where $\alpha(u)$ is the temperature-dependent thermal diffusivity,
\begin{equation}
\alpha(u)=\alpha_0\exp\!\left[\beta(u-u_{\mathrm{ref}})\right].
\label{eq:diffusivity}
\end{equation}
Here, $\alpha_0>0$ is the diffusivity at the reference temperature $u_{\mathrm{ref}}$, and $\beta$ is the exponential dependence parameter. The initial temperature is
\begin{equation}
u(x,0)=u_0(x),
\qquad 0\leq x\leq L.
\label{eq:initial}
\end{equation}
The left boundary is adiabatic. Since $\alpha(u)>0$, the condition is
\begin{equation}
\left.\frac{\partial u}{\partial x}\right|_{x=0}=0.
\end{equation}
At the right boundary, the convective condition is
\begin{equation}
-\alpha(u(L,t))
\left.\frac{\partial u}{\partial x}\right|_{x=L}
=
h(t)\bigl[u(L,t)-u_\infty\bigr],
\qquad 0<t\leq t_f,
\label{eq:right_robin}
\end{equation}
where $u_\infty$ is the ambient temperature.

The following values are used in this test problem: $L=1$, $t_f=1$, $\alpha_0=0.1$, $\beta=1$, $u_{\mathrm{ref}}=0.5$, $u_0(x)=1$, and $u_\infty=0$. The prior of $h(t)$ is Gaussian with mean $0.5$ and standard deviation $0.3$, which corresponds to $\theta=0.09$ in \cref{eq:kl_covariance}.

The unknown $h(t)$ is estimated from temperature measurements at the thermocouple location $x=3L/4$. As in Test Problem 1, we consider four reference profiles: triangular, step, sine--cosine, and triangular--sine. For $0\leq t\leq 1$, they are $h(t)=0.2+0.6\,(1-|2t-1|)$ (triangular); $h(t)=0.8$ for $0.4\leq t<0.7$ and $h(t)=0.3$ otherwise (step); $h(t)=0.5+0.25\sin(2\pi t)+0.15\cos(4\pi t)$ (sine--cosine); and $h(t)=0.2+0.6\,(1-|4t-1|)$ for $t\leq 0.5$ followed by $h(t)=0.5+0.3\sin\!\big(4\pi(t-0.5)\big)$ for $t>0.5$ (triangular--sine). The coefficient is represented by a K--L expansion with prior mean $\langle h(t)\rangle=0.5$, correlation time $\tau=0.1$, and $n=15$ modes. Synthetic measurements are generated with a second-order finite-difference method in space (81 grid points) and the implicit backward Euler method in time \cite{ascher1998} (time step $0.0025$), with Newton iterations at each step. The temperature is recorded every $0.025$, which gives 40 measurements, and Gaussian noise with standard deviation $\sigma_d=0.005$ is added to the computed temperatures.

The DR-RNN is built on a uniform grid of 21 nodes with a time step of $0.0125$, whereas the data-generating solver uses 81 nodes and the time step $0.0025$. It has $K=12$ layers and is trained once on ten trajectories of the full-order solver: two random realizations each of the triangular, step, and sine--cosine profiles, and four random draws of $h(t)$ from K--L expansions. The triangular--sine profile is not a training sample. In this problem, the time-step correction and the input weight are kept fixed at $\bm{\chi}=\bm{1}$ and $\omega=0$, so that the residual is that of the implicit Euler scheme. RML with $N_e=500$ optimization problems gives the ensemble of optimized K--L coefficients. Each problem is solved with the Levenberg--Marquardt method \cite{levenberg1944,marquardt1963}, starting from the maximum a posteriori estimate, and the posterior mean of $h(t)$ is the average of the reconstructed profiles.

\begin{figure}[!t]
\centering
\includegraphics[width=0.92\linewidth]{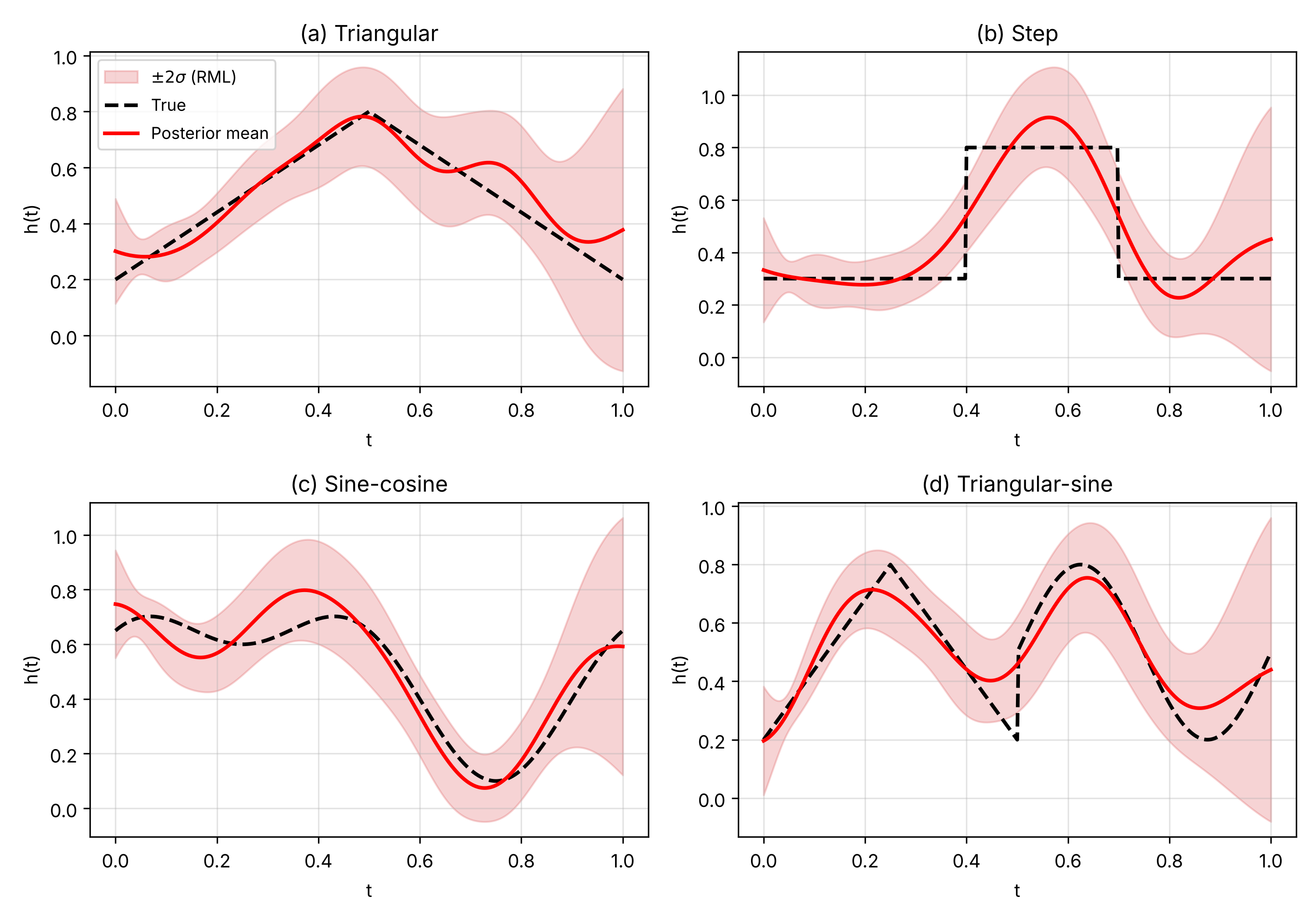}
\caption{Test Problem 2: reconstruction of the time-dependent convective heat-transfer coefficient $h(t)$ for the (a) triangular, (b) step, (c) sine--cosine, and (d) triangular--sine profiles. Black dashed curves show the reference coefficients, red curves show the RML posterior means, and shaded regions show the $\pm 2\sigma$ uncertainty bands of the 500-member ensemble.}
\label{fig:h-profiles}
\end{figure}

\Cref{fig:h-profiles} compares the reconstructed and reference profiles. The posterior mean follows the reference closely in the first half of the time interval for all four profiles, including the triangular--sine profile, which was not used in training. For the triangular profile, the rise and the peak are captured, but the estimate departs from the reference after $t\approx0.6$. The step profile is smoothed: the estimate rises and falls at about the correct times but overshoots the plateau and does not reproduce the sharp edges. For the sine--cosine profile, the large minimum near $t=0.75$ is recovered, whereas the small oscillation between $t=0.1$ and $t=0.4$ is exaggerated. For the triangular--sine profile, the two peaks are captured, the jump at $t=0.5$ is smoothed, and the minimum near $t=0.87$ is shallower than in the reference. In all cases, the uncertainty band is narrowest near the middle of the time interval and widens sharply near $t=1$, where the temperature has decreased and a change of $h(t)$ has little effect on the measurements before the end of the record.

\begin{figure}[!t]
\centering
\includegraphics[width=0.92\linewidth]{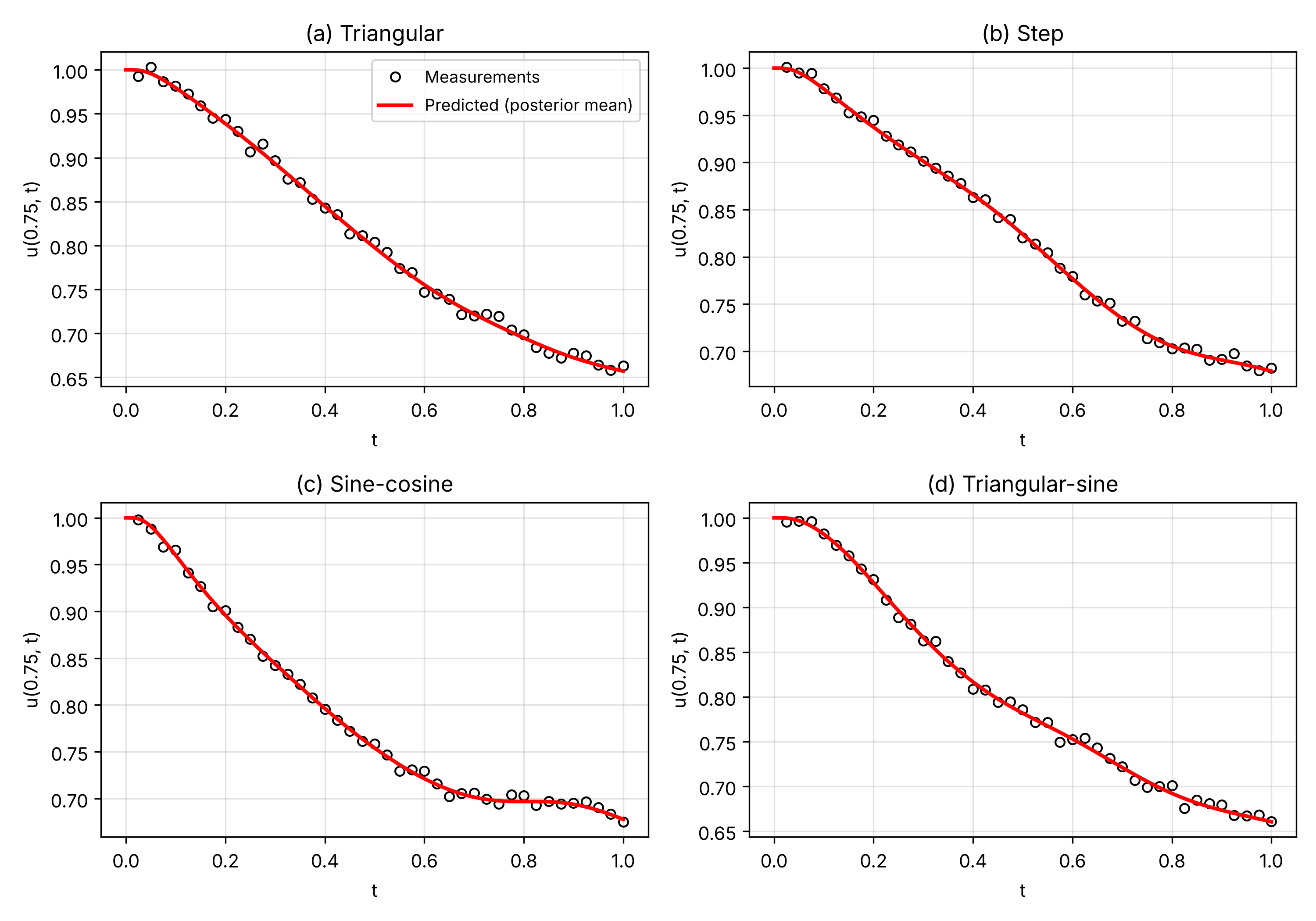}
\caption{Test Problem 2: comparison of measured and predicted temperature histories at the sensor location $x=0.75$ for the (a) triangular, (b) step, (c) sine--cosine, and (d) triangular--sine coefficient profiles. Black open circles show the noisy measurements and red curves show the temperatures computed with the full-order solver for the posterior-mean coefficient.}
\label{fig:h-temperatures}
\end{figure}

We also compare the predicted temperatures with the noisy measurements at $x=0.75$. The temperatures in \Cref{fig:h-temperatures} are computed with the full-order solver, not with the surrogate, for the posterior-mean coefficient. They follow the measurements for all four profiles; the root-mean-square difference from the measurements is between $0.0037$ and $0.0054$, which is at the level of the noise ($\sigma_d=0.005$). The estimated coefficients therefore reproduce the measured response, although, as discussed below, this does not mean that $h(t)$ itself is equally accurate.

\Cref{tab:h-inversion} gives the accuracy of the estimates of $h(t)$ over the 500 ensemble members. The mean coefficient of determination is 0.55 for the triangular profile, 0.66 for the step profile, 0.68 for the sine--cosine profile, and 0.60 for the triangular--sine profile, and the maximum relative error is between 0.44 and 0.55; the median relative error of the members is between 0.20 and 0.25. The values for single members are lower than those of the posterior mean, which averages out the deviations of the individual members: its coefficient of determination is 0.89, 0.83, 0.89, and 0.87 for the four profiles, and its relative error is between 0.11 and 0.19. The spread of the members reflects the posterior uncertainty, which is largest at late times (\Cref{fig:h-profiles}), and it is the main reason for the lower values in the table. The step profile has the lowest posterior-mean accuracy, because its discontinuities cannot be represented by the smooth prior, and the triangular profile has the lowest mean $R^2$ over the members. The errors are larger than in Test Problem 1, because the boundary condition depends on the product of $h(t)$ and the surface temperature, so the information about $h(t)$ decreases as the plate cools. Overall, the results show that the K--L and RML framework with the DR-RNN surrogate can estimate different time-dependent heat-transfer coefficients, including a profile that was not used in the training of the surrogate, and that the ensemble indicates where the estimate is least reliable.

\begin{table}[!htbp]
\centering
\small
\caption{Test Problem 2: accuracy of the estimates of the convective heat-transfer coefficient $h(t)$ over the 500 RML ensemble members. The table gives the mean coefficient of determination $\overline{R^2}$ and the maximum relative error $\varepsilon_{\max}$ (Section~\ref{subsec:metrics}) for each reference profile.}
\label{tab:h-inversion}
\begin{tabular}{lcccc}
\toprule
Metric & Triangular & Step & Sine--cosine & Triangular--sine \\
\midrule
$\overline{R^2}$ ($h(t)$) & 0.5489 & 0.6615 & 0.6785 & 0.5999 \\
$\varepsilon_{\max}$ ($h(t)$) & 0.4442 & 0.5544 & 0.5009 & 0.4820 \\
\bottomrule
\end{tabular}
\end{table}
\FloatBarrier

\subsection{Test Problem 3: Spatial Diffusivity-Field Inversion}
\label{subsec:tp3}

The third problem is a material-field inversion. It tests the method on a spatially distributed unknown, and it is based on a transient heat equation on the one-dimensional domain $x\in[0,1]$ with adiabatic boundaries. Bayesian field inversion and reduced-dimensional surrogates provide the methodological background for this test \cite{stuart2010,kaipio2005,marzouk2007,marzouk2009,kennedy2001,khatoon2019,khatoon2023}. The governing problem is
\begin{equation}
\begin{cases}
\displaystyle
\frac{\partial u}{\partial t}
=
\frac{\partial}{\partial x}
\left(v(x)\frac{\partial u}{\partial x}\right)
+
\displaystyle\sum_{i=1}^{N_s}
\frac{s_i}{\sqrt{2\pi\sigma_i^2}}
\exp\left[-\frac{(x-l_i)^2}{2\sigma_i^2}\right]
\left[1-H(t-0.01)\right],
& 0<x<1,\quad t>0,\\[10pt]
u(x,0)=0,
& 0\leq x\leq 1,\\[4pt]
\displaystyle\frac{\partial u}{\partial x}(0,t)=0,
\qquad
\displaystyle\frac{\partial u}{\partial x}(1,t)=0,
& t>0,
\end{cases}
\label{eq:material_problem}
\end{equation}
where $H(\cdot)$ is the Heaviside function. The equation has three spatially distributed Gaussian heat sources with centres $l_i\in\{0.25,0.5,0.75\}$, strength $s_i=100$, and variance $\sigma_i^2=3\times10^{-3}$. The sources are active only during $t\in[0,0.01]$. The unknown diffusivity field is $v(x)$, and it must satisfy $v(x)>0.1$.

The space--time domain is discretized on a uniform grid with 49 spatial points and 301 time points, and the forward solutions are computed with a second-order finite-difference method in space \cite{leveque2007} and the backward Euler method in time. The unknown vector $\bm{m}$ of Section~\ref{sec:problem_setup} is the logarithmic diffusivity
\begin{equation}
m(x)=\log\bigl(v(x)-0.1\bigr),
\end{equation}
which guarantees $v(x)>0.1$ and is used to define the parametric representation and the plots.

Two reference profiles are examined. The first is the sinusoidal profile $m(x)=\sin(2\pi x)$. The second is a random realization of a zero-mean Gaussian process with the covariance function
\begin{equation}
C(x_1,x_2)=
\exp\left[-\frac{1}{2}
\left(\frac{x_1-x_2}{0.3}\right)^2\right].
\end{equation}

Virtual sensors are placed at selected nodes of the spatial grid, and the temperature is recorded in the interval $t\in[0.01,0.03]$. The data vector is $\bm{d}=\{u(x_1,t_1),\ldots,u(x_{N_x},t_{N_t})\}$, and independent Gaussian noise $\bm{\xi}\sim\mathcal{N}(\bm{0},\sigma_{d}^2\bm{I})$ with $\sigma_{d}=0.05$ is added. The sensors are uniformly distributed with spacing $1/12$, and measurements are taken every $0.0025$. This gives 13 sensor locations and 9 measurement times, so the inversion uses $N_d=13\times9=117$ noisy observations. These form a sparse data set for estimating the unknown field.

The DR-RNN is built on a uniform grid of 25 nodes with a time step of $0.00125$, whereas the data-generating solver uses 49 nodes and a much smaller time step. It is the DR-RNN of Section~\ref{sec:dr_rnn} with $K=12$ layers, and it is trained once on ten trajectories of the full-order solver, computed for random log-diffusivity fields: four draws from the K--L prior, three draws from a Gaussian process with correlation length $0.3$, and three random sinusoids. The two reference fields are not training samples. The first layer is initialized with the Newton matrix at $m=0$, and the layers after the first use the RMSprop-type scaling of \cref{eq:gk}. The time-step correction is kept fixed at $\bm{\chi}=\bm{1}$, and the weight on the previous input is not used, because the only time-dependent input is the source, which is switched off at a fixed time. The unknown field is represented by a K--L expansion with correlation length $\tau=0.1$ and $n=10$ modes, and the prior of $m(x)$ is zero-mean Gaussian with standard deviation $1$. RML with $N_e=500$ optimization problems gives an ensemble of optimized coefficients, which forms the set of posterior samples; as in Test Problem 2, each problem is solved with the Levenberg--Marquardt method, starting from the maximum a posteriori estimate.

\begin{figure}[!t]
\centering
\includegraphics[width=\linewidth]{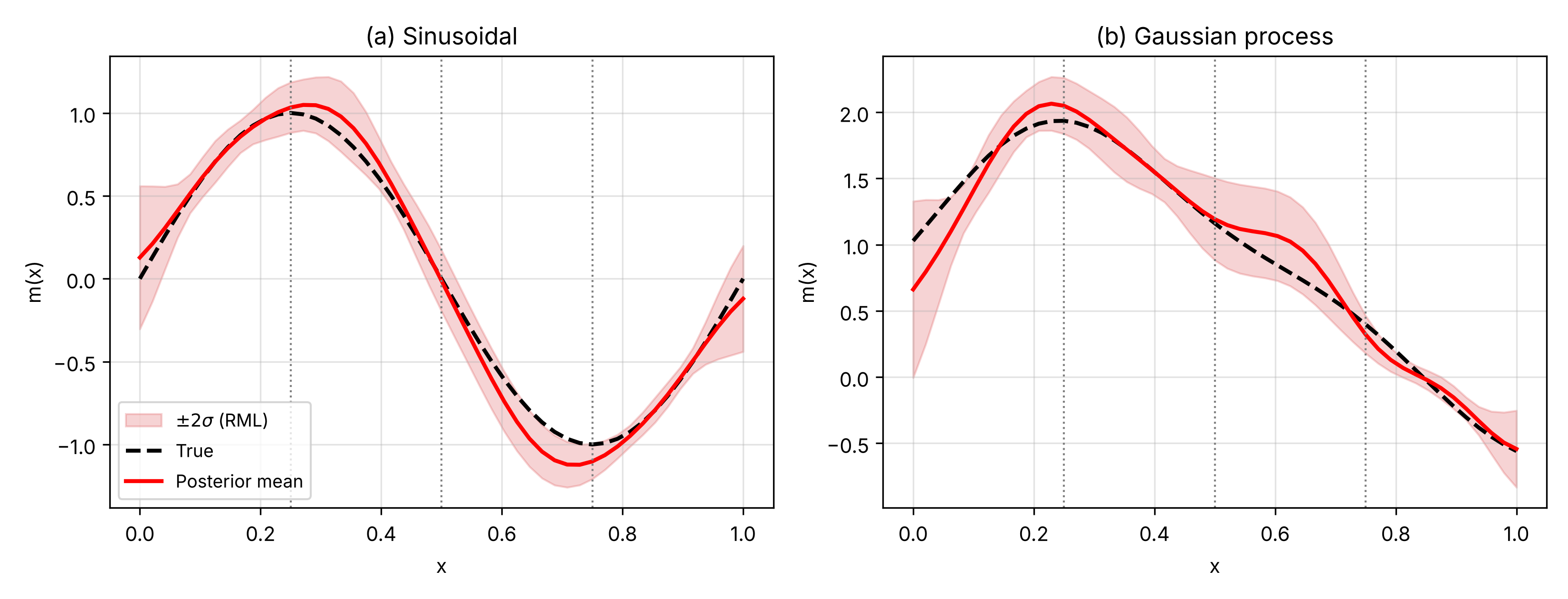}
\caption{Test Problem 3: reconstruction of the logarithmic diffusivity $m(x)=\log(v(x)-0.1)$ for (a) the sinusoidal reference field and (b) the Gaussian-process realization. Black dashed curves show the reference fields, red curves show the RML posterior means, and shaded regions show the $\pm 2\sigma$ uncertainty bands of the 500-member ensemble. Vertical dotted lines mark the centres of the three heat sources.}
\label{fig:material-fields}
\end{figure}

\Cref{fig:material-fields} compares the estimated and reference fields for the two cases. In both, the posterior mean follows the spatial variation of the reference field closely. For the sinusoidal field, the minimum near $x=0.75$ is slightly deeper than in the reference, and the largest deviations are near the two ends of the domain. For the Gaussian-process realization, the estimate is too low near $x=0$ and slightly too high between $x=0.5$ and $x=0.7$. The uncertainty bands are not uniform: they are widest near the boundaries, in particular near $x=0$, and, for the Gaussian-process realization, between $x=0.5$ and $x=0.75$; they are narrowest near the first source centre, where the temperature gradients and therefore the information about the diffusivity are largest.

\begin{figure}[!t]
\centering
\includegraphics[width=0.92\linewidth]{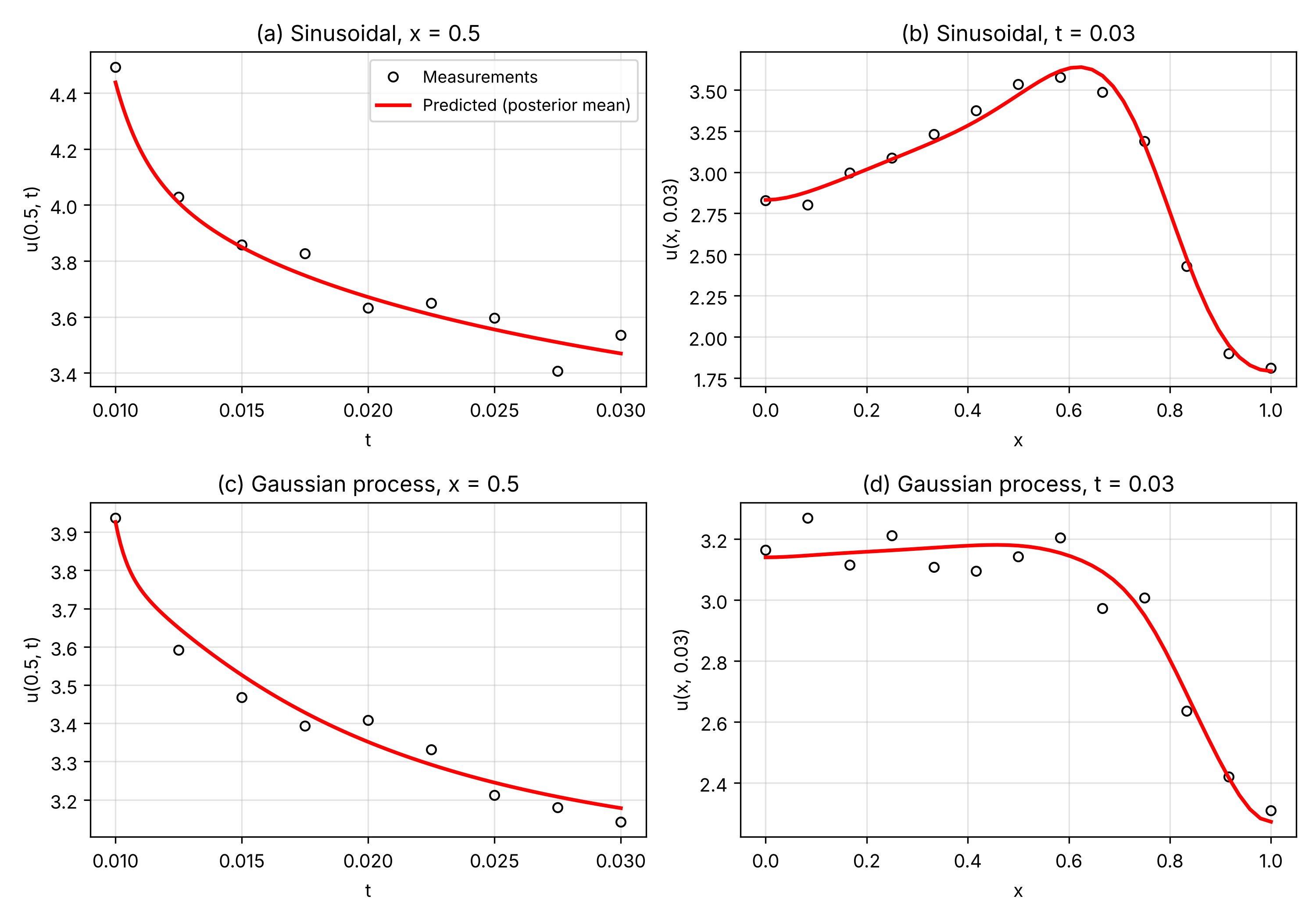}
\caption{Test Problem 3: comparison of measured and predicted temperatures for the two diffusivity fields. Panels (a) and (c) show the temperature history at $x=0.5$ for the sinusoidal and Gaussian-process fields, respectively. Panels (b) and (d) show the corresponding temperature profiles at $t=0.03$ over the 13 sensor locations. Black open circles show the noisy measurements and red curves show the temperatures computed with the full-order solver for the posterior-mean field.}
\label{fig:material-temperatures}
\end{figure}

\Cref{fig:material-temperatures} compares the predicted and measured temperatures. The predictions, computed with the full-order solver for the posterior-mean field, agree with the measurements at the sensor location $x=0.5$ and over the sensor array at $t=0.03$; the root-mean-square difference from all 117 measurements is 0.053 and 0.048 for the two fields, which is at the level of the noise ($\sigma_d=0.05$).

\Cref{tab:material-inversion} gives the accuracy of the estimates of $m(x)$ over the 500 ensemble members. The mean coefficient of determination is 0.97 for the sinusoidal profile and 0.94 for the Gaussian-process realization, and the maximum relative error is 0.29 and 0.28, respectively; no member has a relative error above 1. The median relative error over the members is 0.17 and 0.14, and the posterior mean, which averages out the individual deviations, has $R^2=0.99$ and $0.97$ and a relative error of 0.12 and 0.11. Together, the profile comparisons, the temperature predictions, and the error measures show that the K--L and RML framework can reconstruct a spatially varying diffusivity field from sparse and noisy data.

\begin{table}[!htbp]
\centering
\small
\caption{Test Problem 3: accuracy of the estimates of the logarithmic diffusivity $m(x)=\log(v(x)-0.1)$ over the 500 RML ensemble members. The table gives the mean coefficient of determination $\overline{R^2}$ and the maximum relative error $\varepsilon_{\max}$ (Section~\ref{subsec:metrics}) for the sinusoidal and Gaussian-process reference profiles.}
\label{tab:material-inversion}
\begin{tabular}{lcc}
\toprule
Metric & Sinusoidal & Gaussian-process realization \\
\midrule
$\overline{R^2}$ ($m(x)$) & 0.9705 & 0.9409 \\
$\varepsilon_{\max}$ ($m(x)$) & 0.2883 & 0.2789 \\
\bottomrule
\end{tabular}
\end{table}
\FloatBarrier

\subsection{General Observations}

Four points follow from the three test problems. First, the posterior-mean estimates reproduce the main features of the reference profiles, and the predicted temperatures match the measurements, for both time-dependent boundary quantities and a spatially varying material field. Second, discontinuous profiles are among the most difficult cases (the step profiles in Figures~\ref{fig:heat-flux-profiles} and~\ref{fig:h-profiles}), and in Test Problem 2 the triangular profile also has the lowest mean $R^2$ over the members because the estimate departs from the reference at late times. A likely reason for the difficulty with discontinuities is that the smooth Gaussian prior with a finite number of modes favours smooth functions, and the temperature data are themselves smoothed by diffusion. Third, the uncertainty bands are widest where the data carry the least information, namely at the end of the time interval in the time-dependent problems and in parts of the spatial domain in Test Problem 3. This is the kind of information that the Bayesian ensemble provides in addition to a point estimate. Finally, the high temperature $R^2$ together with the lower $R^2$ of the unknowns in Table~\ref{tab:heat-flux} confirms that fitting the data well is not enough to guarantee an accurate reconstruction in an ill-posed problem.

\section{Conclusions}
\label{sec:conclusions}

This study presented a physics-driven surrogate framework for RML-based Bayesian inference in inverse heat conduction problems. A truncated K--L expansion reduces the unknown function to a few coefficients, a modified DR-RNN approximates the heat-transfer dynamics, and RML combines them to produce an ensemble of approximate posterior estimates. We tested the framework on a time-dependent boundary heat flux, a time-dependent convective heat-transfer coefficient in a medium with temperature-dependent diffusivity, and a spatially varying diffusivity field. In all cases, the posterior-mean estimates captured the main features of the reference profiles, and the predicted temperatures agreed with the measurements. A close temperature fit, however, does not guarantee an accurate unknown: the accuracy of the reconstruction is limited more by the information in the data than by the quality of the fit. Step-shaped profiles and weakly constrained regions, such as the end of the time interval, were recovered less accurately, and the uncertainty bands were widest there. Once trained, the DR-RNN evaluates batches of forward simulations much faster than the full-order solver, which makes hundreds of RML problems practical. The ensemble is only approximate, and a few members may converge to poor solutions. Future work should compare the RML ensemble with MCMC, quantify the surrogate error, include the training cost in the speed comparison, and extend the method to higher-dimensional problems and experimental data.


\end{document}